\documentclass[10pt,a4paper,twocolumn]{article}
\usepackage[utf8]{inputenc}
\usepackage[T1]{fontenc}
\usepackage{amsmath,amssymb}
\usepackage[nofontspec]{newtxtext}
\usepackage{newtxmath}
\usepackage[scaled=0.92]{helvet}
\usepackage[a4paper,top=20mm,bottom=20.5mm,left=17mm,right=17mm,columnsep=7mm]{geometry}
\usepackage{graphicx,booktabs,bm,microtype,xcolor,caption}
\usepackage[numbers,sort&compress,super]{natbib}
\usepackage[colorlinks=true,linkcolor=blue!70!black,citecolor=blue!70!black,urlcolor=blue!70!black]{hyperref}

\DeclareCaptionLabelSeparator{npbar}{\ \textbf{|}\ }
\newcommand{\Th}{\mathrm{Th}}
\newcommand{\CaF}{\mathrm{CaF}_2}
\newcommand{\ThCaF}{^{229}\mathrm{Th}{:}\mathrm{CaF}_2}
\newcommand{\Cfour}{C_{4}}
\newcommand{\dCfour}{\Delta C_{4}}
\newcommand{\dL}{\Delta L}
\newcommand{\dS}{\Delta S}
\newcommand{\Vzz}{V_{zz}}
\newcommand{\drsq}{\Delta\langle r^2\rangle}

\DeclareRobustCommand{\VA}{\mathrm{V}/\text{\AA}\textsuperscript{2}}
\DeclareRobustCommand{\angstrom}{\text{\AA}}
\graphicspath{{figures/}{./}}

\makeatletter
\newcommand{\npheading}[1]{%
  \par\vspace{11pt plus 3pt minus 2pt}%
  \penalty-300%
  {\noindent\normalsize\bfseries\sffamily\raggedright\interlinepenalty=10000 #1\par}%
  \nobreak\vspace{3.5pt}%
  \@afterindentfalse\@afterheading
}
\newcommand{\npmethodheading}[1]{%
  \par\vspace{7.5pt plus 2pt minus 1pt}%
  \penalty-300%
  {\noindent\small\bfseries\sffamily\raggedright\interlinepenalty=10000 #1\par}%
  \nobreak\vspace{2pt}%
  \@afterindentfalse\@afterheading
}
\makeatother

\newcommand{\npauthors}{%
  {\normalsize\bfseries\sffamily Han Wang\textsuperscript{1} \& Rundong Zhao\textsuperscript{1,$\star$}}\par\vspace{4pt}%
  {\footnotesize\sffamily\color{black!78}%
    \textsuperscript{1}School of Physics, Beihang University, Beijing 100191, China.\quad
    \textsuperscript{$\star$}e-mail: \href{mailto:rdzhao@buaa.edu.cn}{rdzhao@buaa.edu.cn}%
  }\par
}

\newcommand{\nptitle}{Identification of the thorium defect sites in $^{229}\mathrm{Th}{:}\mathrm{CaF}_2$ nuclear clocks}

\makeatletter
\renewcommand{\@biblabel}[1]{#1.}
\def\np@gobbleperiod#1{\ifx.#1\else#1\fi}
\let\oldthebibliography\thebibliography
\renewcommand{\thebibliography}[1]{%
  \oldthebibliography{#1}%
  \small\linespread{1.03}\selectfont
  \setlength{\itemsep}{2.2pt plus 1pt}%
  \setlength{\parskip}{0pt}%
  \def\urlprefix{}%
  \renewcommand{\url}[1]{\unskip\np@gobbleperiod}%
}
\makeatother

\begin{document}

\twocolumn[{%
  \begin{@twocolumnfalse}
    {\LARGE\bfseries\sffamily\raggedright \nptitle\par}
    \vspace{8pt}
    \npauthors
    \vspace{9pt}
    {\color{black!55}\hrule height 0.6pt}
    \vspace{7pt}
    {\normalsize\bfseries\linespread{1.15}\selectfont\noindent\ignorespaces
Laser excitation of the nuclear isomer in $^{229}$Th-doped CaF$_2$ ($^{229}\mathrm{Th}{:}\mathrm{CaF}_2$) promises solid-state nuclear clocks of exceptional stability and fundamental-physics sensitivity. Precision spectroscopy resolves four reproducible thorium environments, yet their underlying atomic structures remain unknown. Theoretical studies disagree, predicting even opposite electric-field-gradient signs for the simplest fluoride-compensated monomer, due to symmetry-trapped relaxations and incomplete relativistic treatments. Here we resolve these discrepancies and assign all four spectroscopic sites using an all-electron four-component relativistic framework uniting monopole shifts, electric-field-gradient tensors, M\"ossbauer lineshape bounds, and cage kinetics. We show that all four sites emerge sequentially from a single $\mathrm{Th_{Ca}+2F_i}$ building block: isolated monomers break symmetry and hop rapidly among eight equivalent cages at room temperature, averaging their field gradient to zero to yield cubic Site~1 and its megahertz linewidth. Exothermic pairing during cool-down populates three symmetric dimers matching the quadrupole-split lines: a long-range $[211]$ pair forms primary clock Site~2 without magnetic dipolar broadening, a $[200]$ pair forms Site~4, and a $[110]$ pair forms Site~3 while revealing near-complete cancellation between opposing Dirac spinor densities inside the $^{229}\mathrm{Th}$ nucleus.

    \unskip\par}
    \vspace{7pt}
    {\color{black!55}\hrule height 0.6pt}
    \vspace{13pt}
  \end{@twocolumnfalse}
}]

Optical atomic clocks achieve extraordinary precision by isolating dilute neutral atoms or ions in ultrahigh vacuum. A solid-state nuclear clock operates on a different principle: since an atomic nucleus is five orders of magnitude smaller than its electron cloud and couples weakly to ambient fields, up to $10^{18}\text{ cm}^{-3}$ clock nuclei can be embedded inside a millimeter-scale transparent crystal~\cite{PeikTamm2003,Kazakov2012}. This high nuclear density offers a large gain in quantum projection stability over trapped-ion $^{229}\Th^{3+}$ clocks~\cite{Yamaguchi2024}, provided the host lattice supplies a reproducible local environment. Recent breakthroughs in $^{229}\Th$-doped calcium fluoride ($\ThCaF$), enabled by the $8.36\,\mathrm{eV}$ ($148.4\,\mathrm{nm}$) nuclear isomer of $^{229}\Th$, have progressed rapidly from initial laser excitation~\cite{Tiedau2024,Elwell2024} to vacuum-ultraviolet frequency-comb metrology~\cite{Zhang2024,Higgins2025,Ooi2026}, continuous-wave nuclear absorption~\cite{Morawetz2026,Wang2026AbsPRL}, closed-loop clock stabilization~\cite{ToscaniDeCol2026Nature,Huang2026Nature}, and crystal-resolved laser M\"ossbauer spectroscopy~\cite{Hiraki2026}.

Yet substituting tetravalent $\Th^{4+}$ for divalent $\mathrm{Ca}^{2+}$ injects two excess positive charges per dopant that the fluorite lattice must locally neutralize. Rather than occupying a single site, independently grown $\ThCaF$ crystals reproducibly display four thorium environments in precision spectroscopy: an unsplit cubic resonance (Site~1), a dominant quadrupole-split manifold serving as the primary clock reference (Site~2), and two weaker quadrupole-split satellites (Sites~3 and 4)~\cite{Zhang2024,Morawetz2026,Hiraki2026}. Identifying their defect structures is essential for controlling site populations during crystal growth and predicting thermal shifts and fundamental-constant sensitivities.

Two relativistic hyperfine observables link these spectra to local coordination: the monopole centroid shift $\delta\nu$, which measures changes in electron density inside the nuclear radius, and the electric field gradient (EFG) tensor at the nucleus, whose principal value $\Vzz$ and asymmetry $\eta \in [0,1]$ split the nuclear magnetic-dipole transition into five quadrupole branches. Experimentally, relative to cubic Site~1 ($\Vzz \approx 0$), primary clock Site~2 exhibits a red-shifted centroid and a positive, strongly asymmetric gradient ($\Vzz = +107.8$ to $+109.1\,\VA$, $\eta = 0.57$--$0.59$), whereas minor Sites~3 and 4 carry larger gradients of opposite sign (Table~\ref{tab:atlas})~\cite{Porsev2021,Zhang2024,Higgins2025,Morawetz2026,Hiraki2026}.

Prior first-principles simulations have yielded conflicting assignments~\cite{Dessovic2014,Pimon2022,Takatori2025,Hiraki2026,Morawetz2026,Rehn2026,Li2026,KaiLi2026Linewidth}: symmetry-trapped relaxations and compact supercells produce opposite $\Vzz$ signs ($-68$~\cite{Morawetz2026} versus $+108\,\VA$~\cite{Rehn2026}) even for the canonical $90^\circ$ monomer ($\Th_{\mathrm{Ca}}{+}2\mathrm{F}_i$), while candidate screening often overlooks $\Vzz$ sign, inequivalent-nuclei companion lines, and room-temperature hopping~\cite{Perera2025}. Moreover, conventional pseudopotential methods miss the non-perturbative competition between relativistic $p_{1/2}$ lower-spinor and $s_{1/2}$ densities inside the $Z=90$ nucleus~\cite{VisscherDyall1997,Nikolaev2026PRC,Wang2026JPCL}.

\begin{figure*}[t]
  \centering
  \includegraphics[width=\textwidth]{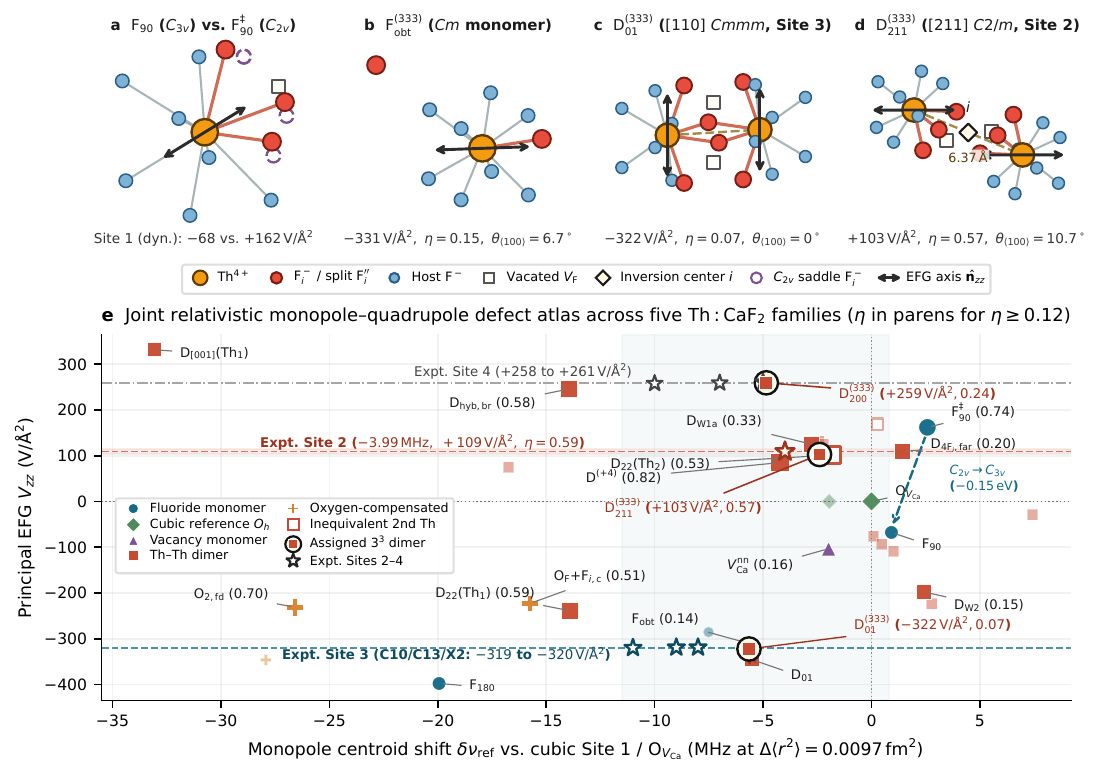}
  \caption{\textbf{Local coordination and relativistic spectroscopic atlas of defect sites in $\ThCaF$.} \textbf{a}--\textbf{d}, Orthographic views of force-converged defect cores and their principal EFG axes ($\hat{\mathbf{n}}_{zz}$): ten-coordinate $C_{3v}$ ground-state monomer $\mathrm{F}_{90}$ (dynamical Site~1) contrasted against the unstable $90^\circ$ saddle point $\mathrm{F}_{90}^{\ddagger}$ in $2{\times}2{\times}2$ (\textbf{a}); diluted $3{\times}3{\times}3$ nine-coordinate mixed-shell monomer $\mathrm{F}_{\mathrm{obt}}^{(333)}$ (\textbf{b}); nearest-neighbor $[110]$ planar fluoride-bridged dimer $\mathrm{D}_{01}^{(333)}$ (minor Site~3) (\textbf{c}); and lowest-energy third-nearest-neighbor $[211]$ dimer $\mathrm{D}_{211}^{(333)}$ ($d_{\Th\Th}=6.37\,\angstrom$, $\theta_{\langle 100\rangle}=10.7^\circ$, primary clock Site~2) (\textbf{d}). \textbf{e}, Joint $(\delta\nu_{\mathrm{ref}},\Vzz)$ hyperfine atlas across five defect families compared with crystal-resolved experimental Sites~2--4 (open stars, relative to cubic Site~1 at the origin)~\cite{Zhang2024,Hiraki2026,Morawetz2026}. Points without $(333)$ superscripts denote $2{\times}2{\times}2$ screening configurations (complete survey and abbreviations in Supplementary Table~1 and Supplementary Fig.~1).}
  \label{fig:atlas}
\end{figure*}

Here we overcome this bottleneck by developing and applying a self-consistent all-electron four-component relativistic framework across $37$ defect configurations spanning five charge-compensation families in $\ThCaF$ (Fig.~\ref{fig:atlas}, Table~\ref{tab:atlas}, and Methods). By combining symmetry-broken relaxations in diluted supercells, four-component EFG tensors, finite-nucleus monopole shifts, label-blind M\"ossbauer spectral bounds, and first-principles transition-state kinetics, our approach eliminates every false-positive candidate by at least two independent observables. Without invoking oxygen impurities or calcium vacancies, we show that all four environments trace back to a single intrinsic $\Th_{\mathrm{Ca}}{+}2\mathrm{F}_i$ family: a dynamical monomer (Site~1) and three symmetric dimers (Sites~2-4). Beyond spectral assignments, this monomer-to-dimer hierarchy reveals how dopant concentration and thermal history control site populations, guiding the synthesis of higher-purity nuclear-clock crystals.

\begin{table*}[!t]
\caption{\textbf{Four-component relativistic hyperfine fingerprints and microscopic site assignments in $\ThCaF$.} Columns list space-group symmetry, monomer isomer energy $\Delta E$ (relative to $\mathrm{F}_{90}$) or stoichiometric dimer binding energy $E_{\mathrm{bind}}$ (relative to $2\mathrm{F}_{90}$), net monopole centroid shift $\delta\nu_{\mathrm{ref}}$ (evaluated at $\drsq = 0.0097\,\mathrm{fm}^2$ relative to cubic $\mathrm{O}_{V_{\mathrm{Ca}}}$ in $2^3$ or $\mathrm{O}_{\mathrm{rem}}^{(0)}$ in $3^3$), principal EFG $\Vzz$, transverse asymmetry $\eta$, principal-axis canting angle $\theta_{\langle 100\rangle}$ from $\langle 100\rangle$, and site assignment. Complete survey, Dirac $\dL/\dS$ decompositions, and conventions are given in Supplementary Note~1 and Supplementary Table~1).}
\label{tab:atlas}
{\footnotesize\sffamily\renewcommand{\arraystretch}{1.12}
\setlength{\tabcolsep}{3.0pt}
\begin{tabular*}{\textwidth}{@{\extracolsep{\fill}}llcccccl@{}}
\toprule
\textbf{Defect / Experimental site} & \textbf{Sym.} & $\bm{\Delta E}$ \textbf{(eV)} & $\bm{\delta\nu_{\mathrm{ref}}}$ \textbf{(MHz)} & $\bm{\Vzz}$ \textbf{($\VA$)} & $\bm{\eta}$ & $\bm{\theta_{\langle 100\rangle}}$ & \textbf{Microscopic assignment / Status} \\
\midrule
\multicolumn{8}{@{}l}{\textit{Representative monomers ($2{\times}2{\times}2$ supercells unless noted; $\Delta E$ relative to $\mathrm{F}_{90}$)}} \\
$\mathrm{O}_{V_{\mathrm{Ca}}}$ (remote $V_{\mathrm{Ca}}$) & $Pm\bar{3}m$ & ---$^{\mathrm{a}}$ & $0.00$ & $0.0$ & --- & --- & \textbf{Site 1} (dilute static $O_h$) \\
$\mathrm{F}_{90}$ ($C_{3v}$ $2\mathrm{F}_i$ minimum)$^{\mathrm{b}}$ & $R3m$ & $0$ & $+0.92$ & $-67.7$ & $0.000$ & $54.7^\circ$ & \textbf{Site 1} (octant-averaged $\langle V_{ij}\rangle = 0$) \\
$\mathrm{F}_{90}^{\ddagger}$ ($90^\circ$ saddle point) & $Amm2$ & $+0.150$ & $+2.58$ & $+162.0$ & $0.741$ & $45.0^\circ$ & Unstable saddle ($2.09i\,\mathrm{THz}$) \\
$\mathrm{F}_{180}$ (linear $2\mathrm{F}_i$) & $P4/mmm$ & $+0.778$ & $-19.94$ & $-397.9$ & $0.000$ & $0.0^\circ$ & Excluded ($\Vzz < 0$) \\
$\mathrm{F}_{\mathrm{obt}}^{(333)}$ (mixed-shell $2\mathrm{F}_i$, $3^3$) & $Cm$ & $+1.089$ & $-5.60$ & $-331.0$ & $0.146$ & $6.7^\circ$ & Excluded ($\tau_{295\,\mathrm{K}} \sim 90\,\mathrm{ns}$) \\
\midrule
\multicolumn{8}{@{}l}{\textit{Coupled $\Th$--$\Th$ dimers ($3{\times}3{\times}3$ diluted supercells; $E_{\mathrm{bind}}$ relative to $2\mathrm{F}_{90}$)}} \\
$\mathrm{D}_{211}^{(333)}$ ($[211]$ $4\mathrm{F}_i$, $6.37\,\angstrom$)$^{\mathrm{c}}$ & $C2/m$ & $-1.024$ & $-2.40$ & $+102.6$ & $0.569$ & $10.7^\circ$ & \textbf{Site 2} (primary clock, $91.1\%$ pairs) \\
$\mathrm{D}_{01}^{(333)}$ ($[110]$ $4\mathrm{F}_i$, $4.00\,\angstrom$)$^{\mathrm{c}}$ & $Cmmm$ & $-0.761$ & $-5.65$ & $-322.4$ & $0.066$ & $0.0^\circ$ & \textbf{Site 3} ($[110]$ bridge, $2.8\%$ pairs) \\
$\mathrm{D}_{200}^{(333)}$ ($[200]$ $4\mathrm{F}_i$, $5.10\,\angstrom$)$^{\mathrm{c}}$ & $Amm2$ & $-0.742$ & $-4.85$ & $+259.4$ & $0.236$ & $13.7^\circ$ & \textbf{Site 4} ($[200]$ bridge, $4.6\%$ pairs) \\
$\mathrm{D}_{22}$ (asymmetric $4\mathrm{F}_i$, $2^3$) & $P1$ & $-0.497^{\mathrm{a}}$ & $-13.9$/$-1.8$ & $-239$/$+102$ & $0.59$/$0.53$ & $33.5^\circ$/$43.2^\circ$ & Excluded (companion $\le 0.59\%$) \\
$\mathrm{D}_{\mathrm{W1a}}^{(333)}$ (Willis $2{:}1{:}5$ cluster) & $Cm$ & $-0.281$ & $-3.66$ & $+146.4$ & $0.286$ & $52.8^\circ$ & Excluded ($\eta, \Vzz$ mismatch) \\
\midrule
\multicolumn{8}{@{}l}{\textit{Experimental benchmarks ($\delta\nu_{\mathrm{ref}}$ relative to cubic Site~1 within each crystal)}} \\
Site 1 (cubic)~\cite{Hiraki2026,Morawetz2026} & $O_h$ & --- & $0$ (ref.) & $+0.02(4)$ & --- & --- & Dynamical $\mathrm{F}_{90}$ + dilute $O_h$ \\
Site 2 (comb / CW)$^{\mathrm{d}}$~\cite{Zhang2024,Higgins2025,Morawetz2026} & --- & --- & $-3.99(2)$ & $+109.1(7)$ & $0.59163(5)$ & --- & Primary clock manifold \\
Site 3 (C10 / C13 / X2)$^{\mathrm{d}}$~\cite{Hiraki2026} & --- & --- & $-9$/$-8$/$-11$ & $-319$/$-319$/$-320$ & $0.22$/$0.05$/$0.18$ & --- & Minor negative-$\Vzz$ satellite \\
Site 4 (C10 / C13 / X2)$^{\mathrm{d}}$~\cite{Hiraki2026} & --- & --- & $-5$/$-7$/$-10$ & $+261$/$+259$/$+258$ & $0.00$/$0.00$/$0.21$ & --- & Minor positive-$\Vzz$ satellite \\
\bottomrule
\end{tabular*}
\vspace{3pt}
{\scriptsize\rmfamily\linespread{1.04}\selectfont\noindent
$^{\mathrm{a}}$Vacancy reference (different stoichiometry from $\mathrm{F}_{90}$): nearest-neighbor $V_{\mathrm{Ca}}^{\mathrm{nn}}$ binds by $-0.776\,\mathrm{eV}$ ($\Vzz=-103.2\,\VA$); $\mathrm{D}_{22}$ binding energy from $3{\times}3{\times}3$ ($-0.466\,\mathrm{eV}$ in $2^3$).
$^{\mathrm{b}}$Eight-octant hopping ($E_a = 0.136$--$0.150\,\mathrm{eV}$, $\nu_0 = 4.56\times 10^{12}\,\mathrm{s}^{-1}$) averages $\langle V_{ij}\rangle = 0$ with $0.63$--$1.08\,\mathrm{MHz}$ Lorentzian FWHM at $295\,\mathrm{K}$.
$^{\mathrm{c}}$Full $328$-atom $3{\times}3{\times}3$ four-component values; $(V_{zz}, \eta)$ include core polarization $\Delta\mathcal{B}_{\mathrm{cp}}$ (plus embedded-cluster $\Delta\mathrm{PBE0}$ for $D_{211}$ and $D_{200}$; breakdown in Methods and Supplementary Table~2).
$^{\mathrm{d}}$Site~2 at $295\,\mathrm{K}$: $\Vzz = +107.8(7)\,\VA$, $\eta=0.57183(9)$~\cite{Higgins2025,Morawetz2026}; Sites~3 and 4 list crystal-resolved M\"ossbauer values across C10, C13, and X2~\cite{Hiraki2026}.
\par}}
\end{table*}


\npheading{Symmetry breaking and dynamical narrowing at cubic Site 1}
We begin with the most basic structural question: can primary clock Site~2, with its positive field gradient ($\Vzz \approx +109\,\VA$), arise from an isolated charge-neutral thorium monomer? Surveying all relaxed monomer geometries across interstitial-fluoride, calcium-vacancy, and oxygen-substituted compensation families reveals a universal sign rule: every genuine local-minimum monomer exhibits a negative principal gradient, $\Vzz < 0$ (Fig.~\ref{fig:atlas}e, Table~\ref{tab:atlas}, and Supplementary Table~1). This sign rule originates from semicore shell polarization: whenever local anionic compensators (interstitial $\mathrm{F}_i^-$ or substitutional $\mathrm{O}^{2-}$ ions) approach $\Th^{4+}$ along a preferred axis or face, Pauli repulsion and electrostatic forces deform the closed thorium $6p$ shell, strongly amplifying the negative electronic $\Vzz$ along the shortest ligand axis.

Why, then, did a recent $377$-atom calculation for the $90^\circ$ monomer ($\Th_{\mathrm{Ca}}{+}2\mathrm{F}_i$) predict a positive gradient near Site~2~\cite{Rehn2026}? Reconstructing that supercell points to a symmetry-protected saddle trap (Fig.~\ref{fig:atlas}a): when two interstitial $\mathrm{F}_i^-$ ions occupy adjacent empty cubes at $90^\circ$, unperturbed relaxation stalls at a mirror-symmetric configuration ($\mathrm{F}_{90}^{\ddagger}$) solely because lateral forces cancel by symmetry, leaving an unstable out-of-plane kick-out mode with imaginary frequency $2.09i\,\mathrm{THz}$ (Methods and Supplementary Note~2). Breaking this mirror symmetry pushes one host fluoride into a three-fluoride cluster along $\langle 111\rangle$, lowering the energy by $0.14$--$0.15\,\mathrm{eV}$ into the ten-coordinate ground-state monomer $\mathrm{F}_{90}$ and inverting $\Vzz$ to $-67.7\,\VA$ ($\eta = 0$). Even if local strain stabilized $\mathrm{F}_{90}^{\ddagger}$, its spectroscopic signature still contradicts Site~2 across three observables: an underestimated asymmetry $\eta=0.266$ ($0.741$ in $2\times 2\times 2$, Table~\ref{tab:atlas}), an inverted inner-branch ordering, and a positive rather than negative monopole shift (Methods and Supplementary Note~2). Static $\Th_{\mathrm{Ca}}{+}2\mathrm{F}_i$ therefore cannot host the primary clock transition.

\begin{figure*}[t]
  \centering
  \includegraphics[width=0.97\textwidth]{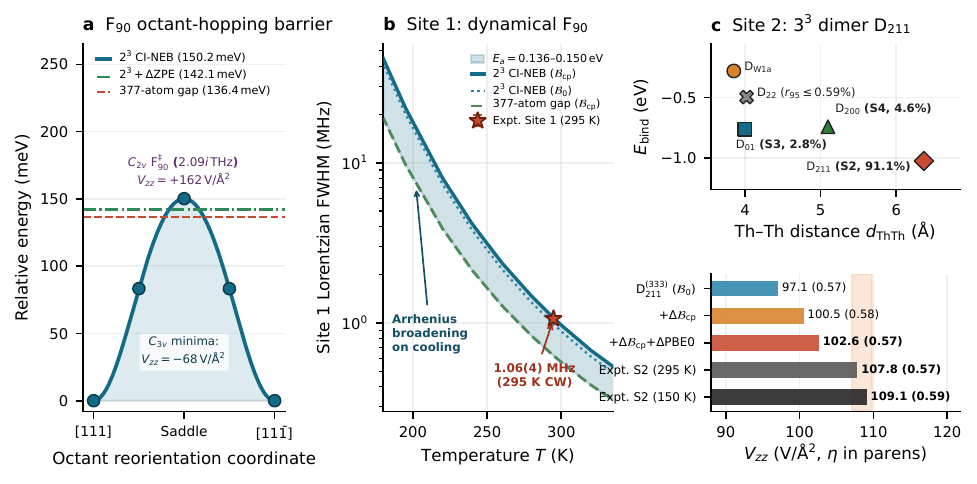}
  \caption{\textbf{Dynamical narrowing at cubic Site~1 and long-range $[211]$ pairing at primary clock Site~2.} \textbf{a}, Minimum-energy pathway for $\mathrm{F}_{90}$ octant hopping between adjacent $\langle 111\rangle$ minima across the $90^\circ$ saddle point $\mathrm{F}_{90}^{\ddagger}$ ($2.09i\,\mathrm{THz}$). \textbf{b}, Motionally narrowed Site~1 Lorentzian full-width at half-maximum (FWHM) obtained from the eight-octant stochastic Liouville equation across $E_a = 0.136$--$0.150\,\mathrm{eV}$, reproducing the $295\,\mathrm{K}$ continuous-wave absorption linewidth~\cite{Morawetz2026} (red star) and predicting reversible Arrhenius broadening upon cooling. \textbf{c}, Stoichiometric dimer binding energy $E_{\mathrm{bind}}$ versus $\Th\text{--}\Th$ separation across diluted $3{\times}3{\times}3$ supercells with $1100\,\mathrm{K}$ Boltzmann shares (top), and progression of full $328$-atom $\mathrm{D}_{211}$ $(\Vzz,\eta)$ toward experimental Site~2~\cite{Zhang2024,Higgins2025,Morawetz2026} upon adding core polarization and hybrid exchange (bottom).}
  \label{fig:dyn_s2}
\end{figure*}

This resolution raises an immediate question: if $\mathrm{F}_{90}$ is the lowest-energy isolated thorium defect in $\CaF$, why is its static quadrupole splitting ($\Vzz = -67.7\,\VA$) absent from room-temperature laser M\"ossbauer spectra~\cite{Hiraki2026}? The answer lies in thermally activated cage dynamics (Fig.~\ref{fig:dyn_s2}a,b). Inside the cubic fluorite host, the $\langle 111\rangle$-oriented $\mathrm{F}_{90}$ triad has eight equivalent orientations (octants) pointing toward the corners of the coordination cube. Minimum-energy pathway calculations show that adjacent octants interconvert directly through the $\mathrm{F}_{90}^{\ddagger}$ saddle over a low barrier of $E_a = 0.136$--$0.150\,\mathrm{eV}$ (Fig.~\ref{fig:dyn_s2}a). At room temperature, concerted fluoride exchange drives sub-nanosecond hopping across all eight octants---nearly four orders of magnitude faster than the megahertz nuclear quadrupole interaction. Since these eight orientations sample the cube symmetrically, rapid reorientation averages the EFG to zero, collapsing the symmetry-broken monomer into the unsplit resonance of cubic Site~1 alongside remotely compensated $O_h$ centers.

Fast octant hopping also explains why cubic Site~1 exhibits a room-temperature linewidth of $1.06(4)\,\mathrm{MHz}$, an order of magnitude broader than the $\sim 100\,\mathrm{kHz}$ $^{19}\mathrm{F}$ spin-bath floor~\cite{Zhang2024,Higgins2025,KaiLi2026Linewidth}. Whereas static $O_h$ centers would yield a narrow line, quadrupole fluctuations over finite residence times partially dephase the transition. Solving the eight-octant stochastic Liouville equation using our first-principles barrier and attempt frequency yields a room-temperature Lorentzian width of $0.63$--$1.08\,\mathrm{MHz}$, matching experiment without adjustable parameters (Fig.~\ref{fig:dyn_s2}b). Cooling into the $240$--$195\,\mathrm{K}$ window slows this hopping exponentially, predicting reversible Arrhenius broadening of Site~1 from $\sim 1\,\mathrm{MHz}$ to beyond $15\,\mathrm{MHz}$ before individual orientations freeze out below $\sim 150\,\mathrm{K}$.

\npheading{Long-range $[211]$ thorium pairing at primary clock Site 2}
Given that every unpinned neutral monomer either exhibits $\Vzz < 0$ or averages dynamically into cubic Site~1, the static positive field gradient of primary clock Site~2 must originate from coupled multi-thorium complexes. Multi-observable spectroscopy imposes strict selection rules that eliminate all previously proposed pair geometries (Table~\ref{tab:atlas} and Supplementary Note~2). Foremost is crystallographic equivalence of the two thorium nuclei ($\Th_1 \equiv \Th_2$). In low-symmetry nearest-neighbor pairs such as asymmetric $\mathrm{D}_{22}$, tuning one thorium site near $+102\,\VA$ forces its partner onto a strongly negative gradient ($-239\,\VA$) at a shifted centroid; yet companion-peak analysis across all six public M\"ossbauer scans caps any unquenched partner signal below $0.6\%$ of Site~2 intensity (Methods and Supplementary Note~2). Conversely, symmetric nearest-neighbor Willis split-interstitial clusters miss $(\Vzz,\eta)$ substantially, whereas a bare $\langle 110\rangle$ $\Th^{4+}\text{--}\Th^{4+}$ pair~\cite{Hiraki2026,Morawetz2026,KaiLi2026Linewidth} lacking all four compensating $\mathrm{F}_i^-$ ions incurs a prohibitive energy penalty exceeding $7\,\mathrm{eV}$.

Prior first-principles searches missed the true ground-state dimer because conventional $2{\times}2{\times}2$ fluorite supercells ($\sim 10.9\,\angstrom$) are too small: thorium ions separated beyond nearest neighbors lie almost as close to their periodic images as to each other, linking isolated medium-range pairs into artificial infinite chains. Relaxing $50$ distinct pair configurations across nearest- and non-nearest-neighbor separations inside diluted $328$-atom ($3{\times}3{\times}3$) supercells eliminates this artifact and uncovers an inversion-symmetric third-nearest-neighbor $[211]$ dimer, $\mathrm{D}_{211}$, with $d_{\Th\Th} = 6.37\,\angstrom$ (Fig.~\ref{fig:atlas}d and Fig.~\ref{fig:dyn_s2}c). With a binding energy of $E_{\mathrm{bind}} = -1.024\,\mathrm{eV}$ relative to two isolated $\mathrm{F}_{90}$ monomers, $\mathrm{D}_{211}$ is $0.263\,\mathrm{eV}$ more stable than the lowest $[110]$ ($-0.761\,\mathrm{eV}$) and $[200]$ ($-0.742\,\mathrm{eV}$) dimers.

This preference for $6.37\,\angstrom$ pairing over $4.00\,\angstrom$ nearest-neighbor contact reflects a fundamental difference between tetravalent actinides and trivalent rare-earth clusters in $\CaF$ (Fig.~\ref{fig:dyn_s2}c). Trivalent lanthanides carry only one excess positive charge per cation and readily form compact nearest-neighbor pairs, whereas packing two tetravalent $\Th^{4+}$ ions and four interstitial $\mathrm{F}_i^-$ ions into adjacent $[110]$ cages ($4.00\,\angstrom$) doubles the excess cationic charge density and imposes strong $\Th^{4+}\text{--}\Th^{4+}$ Coulomb repulsion and steric crowding. Stepping out to the $[211]$ vector ($6.37\,\angstrom$) relieves direct cation repulsion while allowing the two ten-coordinate fluoride cages, related across a central inversion point $i$ (Fig.~\ref{fig:atlas}d), to share elastic strain and multipole fields cooperatively across the intervening fluorite bridge. Separating the two cages further to $[220]$ ($7.55\,\angstrom$) forfeits this cooperative lattice relaxation and raises the energy back by $\sim 1.0\,\mathrm{eV}$, establishing $\mathrm{D}_{211}$ as a genuine bound global minimum. Thermodynamically, this $0.26\,\mathrm{eV}$ stabilization has an immediate spectroscopic consequence: within the equilibrium dimer pool at a representative cation-pairing freeze-in temperature of $1100\,\mathrm{K}$, $\mathrm{D}_{211}$ captures $91.1\%$ of all thorium pairs versus $2.8\%$ for the nearest-neighbor $[110]$ dimer---a parameter-free $32{:}1$ dominance that explains why Site~2 outshines Site~3 by $16{:}1$ to $66{:}1$ across independently grown crystals~\cite{Hiraki2026}.

Importantly, full $328$-atom four-component relativistic evaluation of $\mathrm{D}_{211}$ reproduces every spectroscopic observable of primary clock Site~2 simultaneously (Fig.~\ref{fig:dyn_s2}c and Table~\ref{tab:atlas}). Exact inversion symmetry enforces $\Th_1 \equiv \Th_2$, guaranteeing a single five-line quadrupole manifold with zero companion peak. Retaining the partner $\Th{+}2\mathrm{F}_i^-$ cage at $6.37\,\angstrom$ inside the periodic solid is essential: its medium-range electrostatic pull and elastic coupling cant the principal EFG axis by $10.7^\circ$ off $\langle 100\rangle$ and tune the transverse asymmetry to $\eta = 0.57$--$0.58$, matching the room-temperature clock value ($\eta = 0.572$) and inner-branch ordering (Supplementary Table~3). Simultaneously, $\mathrm{D}_{211}$ yields a red-shifted monopole centroid ($\delta\nu = -2.4\,\mathrm{MHz}$ relative to Site~1, matching the sign and scale of the measured $-4.0\,\mathrm{MHz}$ offset subject to the $\sim 27\%$ nuclear $\drsq$ uncertainty~\cite{Safronova2018,Zhang2024}), while including core polarization and hybrid exchange converges $\Vzz$ to $+102.6\,\VA$, within $4.8\%$ of the room-temperature $+107.8\,\VA$ benchmark (Methods).

\begin{figure*}[t]
  \centering
  \includegraphics[width=0.94\textwidth]{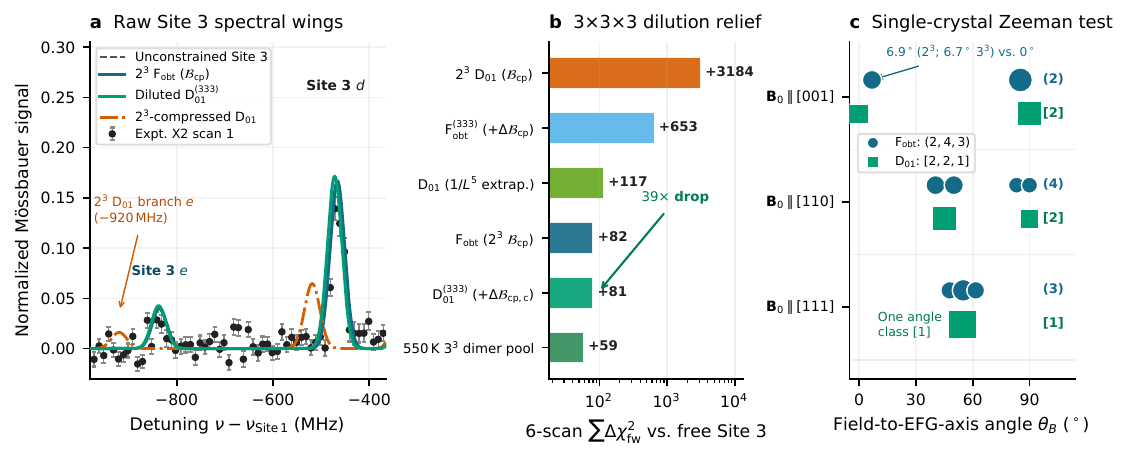}
  \caption{\textbf{Supercell-dilution assignment and single-crystal Zeeman signature of minor Site~3.} \textbf{a}, Label-blind Racah M1 fits to the negative-detuning M\"ossbauer wing of crystal X2 (scan~1, isolated Site~3 branches $e$ and $d$)~\cite{Hiraki2026,HirakiZenodo2026}: $2{\times}2{\times}2$-compressed $\mathrm{D}_{01}$ (dash-dotted orange) overshoots branch $e$ to $-920\,\mathrm{MHz}$, whereas diluted $3{\times}3{\times}3$ $\mathrm{D}_{01}$ (solid green) and compact $2^3$ $\mathrm{F}_{\mathrm{obt}}$ (solid blue) reproduce the measured wing. \textbf{b}, Cumulative six-scan lineshape mismatch $\sum\Delta\chi^2_{\mathrm{fw}}$ relative to unconstrained Site~3 across compact $2^3$ and diluted $3^3$ models (including the $550\text{ K}$ nearest-neighbor $\mathrm{D}_{01}/\mathrm{D}_{22}$ mixture; Supplementary Table~4). \textbf{c}, Distinct magnetic-field-to-axis angles $\theta_B=\arccos|\hat{\mathbf B}_0\cdot\hat{\mathbf n}_{zz}|$ across the $24$ cubic orientations under $\mathbf{B}_0 \parallel [001]$, $[110]$, and $[111]$, contrasting canted $\mathrm{F}_{\mathrm{obt}}$ ($6.9^\circ$ in $2^3$; $6.7^\circ$ in $3^3$) against symmetry-locked $\mathrm{D}_{01}$ ($\theta_{\langle 100\rangle} = 0^\circ$).}
  \label{fig:site3}
\end{figure*}

\npheading{Relativistic spinor interference and Site 3 assignment}
If medium-range pairing accounts for primary clock Site~2, how do closer thorium pairs relate to minor Site~3 ($\Vzz \approx -319\,\VA$)? In previous $2{\times}2{\times}2$ supercell studies, Site~3 staged a close contest between two structurally distinct candidates (Fig.~\ref{fig:atlas}b,c): a nine-coordinate mixed-shell monomer ($\mathrm{F}_{\mathrm{obt}}$, with one interstitial $\mathrm{F}_i^-$ in the first shell and the second in the next shell~\cite{Rehn2026}) and the ten-coordinate nearest-neighbor $[110]$ planar fluoride-bridged dimer ($\mathrm{D}_{01}$~\cite{Li2026}). In a compact $2{\times}2{\times}2$ cell, periodic image crowding squeezes the extended $[110]$ dimer along its $\Th\text{--}\Th$ axis, over-compressing its planar fluoride bridge to $\Vzz = -355\,\VA$ and pushing its outer M\"ossbauer absorption branch nearly $85\,\mathrm{MHz}$ past the experimental wing (dash-dotted orange curve in Fig.~\ref{fig:site3}a).

Diluting both defects into $3{\times}3{\times}3$ supercells relieves this artificial image pressure and reverses the Site~3 assignment completely (Fig.~\ref{fig:site3}a,b). Allowed to relax in an uncrowded host matrix, the $[110]$ dimer expands its first-shell bonds slightly and relaxes $\Vzz$ to $-322.4\,\VA$ with near-axial symmetry ($\eta = 0.066$), matching experimental Site~3 across all three crystals ($-319$ to $-320\,\VA$) and cutting the cumulative six-scan M\"ossbauer mismatch nearly fortyfold (solid green curve in Fig.~\ref{fig:site3}a,b; Methods, Supplementary Note~2, Supplementary Table~4, and Supplementary Fig.~2). By contrast, supercell dilution shifts $\mathrm{F}_{\mathrm{obt}}$ away from experiment to $-331\,\VA$. Defect thermodynamics and kinetics reinforce this assignment independently: whereas $\mathrm{D}_{01}$ is strongly bound ($-0.761\,\mathrm{eV}$), $\mathrm{F}_{\mathrm{obt}}$ is a metastable isomer sitting $+1.09\,\mathrm{eV}$ above $\mathrm{F}_{90}$ behind a $0.35\,\mathrm{eV}$ kick-out barrier. That low barrier implies a room-temperature lifetime of $\sim 90\,\mathrm{ns}$, ensuring that $\mathrm{F}_{\mathrm{obt}}$ anneals rapidly into $\mathrm{F}_{90}$ and explaining why minor Site~3 grows superlinearly with thorium concentration as a multi-ion defect~\cite{Hiraki2026}.

\begin{figure*}[t]
  \centering
  \includegraphics[width=0.93\textwidth]{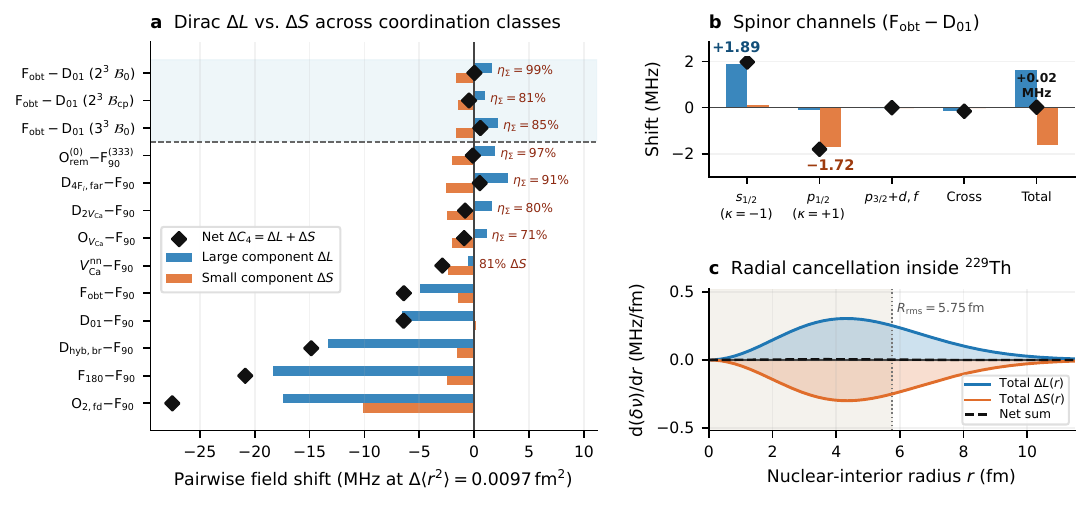}
  \caption{\textbf{Relativistic Dirac spinor cancellation masking coordination contrast at the $^{229}\Th$ nucleus.} \textbf{a}, Large-component ($\dL$, blue) and small-component ($\dS$, orange) nuclear-interior frequency shifts (black diamonds: net shift $\dCfour = \dL + \dS$ at $\drsq = 0.0097\,\mathrm{fm}^2$), showing symmetric cancellation fractions $\eta_\Sigma = 1 - \vert{}\Delta L + \Delta S\vert{}/(\vert{}\Delta L\vert{} + \vert{}\Delta S\vert{})$ of $81\%$--$99\%$ on the reference-independent difference $\mathrm{F}_{\mathrm{obt}}-\mathrm{D}_{01}$ (top shaded block) and contrasting open versus short-bond regimes relative to $\mathrm{F}_{90}$. \textbf{b}, Periodic relativistic spinor-channel decomposition of $\mathrm{F}_{\mathrm{obt}}-\mathrm{D}_{01}$ ($2\times 2\times 2$, $\mathcal{B}_0$), isolating opposing $s_{1/2}$ ($\dL = +1.89\,\mathrm{MHz}$) and semicore $6p_{1/2}$ ($\dS = -1.72\,\mathrm{MHz}$) responses that yield a net $+0.02\text{ MHz}$ shift after including the $-0.15\text{ MHz}$ two-center $\mathrm{Th}\text{--}\mathrm{F}$ cross term. \textbf{c}, Radial differential field-shift integrand $\mathrm{d}(\delta\nu)/\mathrm{d}r$ inside the $^{229}\Th$ nuclear charge radius ($R_{\mathrm{rms}} = 5.75\,\mathrm{fm}$, dotted line).}
  \label{fig:ls}
\end{figure*}

Beyond resolving Site~3, the near-degeneracy between nine-coordinate $\mathrm{F}_{\mathrm{obt}}$ and ten-coordinate $\mathrm{D}_{01}$ uncovers an unexpected relativistic phenomenon inside the $^{229}\Th$ nucleus. In conventional M\"ossbauer spectroscopy of lighter nuclei such as $^{57}\mathrm{Fe}$, isomer shifts track coordination number monotonically because non-relativistic contact density $|\psi(0)|^2$ samples only $s$ orbitals. Here, removing a first-shell fluoride ligand from ten-coordinate $\mathrm{D}_{01}$ to nine-coordinate $\mathrm{F}_{\mathrm{obt}}$ reorganizes local bonding substantially, yet their unsplit $^{229}\Th$ monopole shifts are virtually indistinguishable ($-5.60$ versus $-5.65\,\mathrm{MHz}$ in Table~\ref{tab:atlas}). Decomposing the four-component finite-nucleus shift into upper (large, $\dL$) and lower (small, $\dS$) Dirac spinor components reveals why textbook contact-density intuition fails: across basis sets, functionals, and supercell sizes, substantial opposite-sign $\dL$ and $\dS$ shifts cancel each other by $81\%$--$99\%$ between $\mathrm{F}_{\mathrm{obt}}$ and $\mathrm{D}_{01}$ (Fig.~\ref{fig:ls}a and Supplementary Note~3).

Projecting the periodic Dirac density matrix onto relativistic atomic spinor shells traces this cancellation to a tug-of-war between two shells inside the nucleus (Fig.~\ref{fig:ls}b,c). On one hand, lowering coordination from $10$ to $9$ relieves Pauli exclusion pressure from surrounding fluoride ligands, allowing thorium $s_{1/2}$ shells to relax inward and raise the nuclear-interior large component ($\dL = +1.89\,\mathrm{MHz}$). On the other hand, the remaining nine $\Th\text{--}\mathrm{F}$ bonds contract, strengthening covalent hybridization between ligand $\mathrm{F}\,2p$ orbitals and the relativistic thorium $6p_{1/2}$ semicore shell. As strong spin--orbit coupling gives a Dirac $p_{1/2}$ spinor a spherical $s_{1/2}$-like lower component that penetrates deep inside the heavy nucleus~\cite{Nikolaev2026PRC}, ligand hybridization depletes $6p_{1/2}$ population and pulls the small component sharply downward ($\dS = -1.72\,\mathrm{MHz}$). These two opposing channels cancel almost completely, rendering the scalar centroid shift blind to coordination number. Fortunately, single-crystal Zeeman spectroscopy~\cite{Ooi2026} bypasses this blind spot through tensor symmetry (Fig.~\ref{fig:site3}c): in planar $\mathrm{D}_{01}$, mirror symmetry locks the principal EFG axis strictly along $\langle 100\rangle$ ($\theta_{\langle 100\rangle} = 0^\circ$), collapsing all 24 cubic orientations onto a single $54.7^\circ$ Zeeman family under $\mathbf{B}_0 \parallel [111]$, whereas canted $\mathrm{F}_{\mathrm{obt}}$ ($6.7^\circ$ in $3^3$; $6.9^\circ$ in $2^3$) and $\mathrm{D}_{211}$ ($10.7^\circ$) split into three distinct families.

\npheading{Unified monomer-to-dimer hierarchy for clock engineering}
With the cubic line (Site~1), the primary clock manifold (Site~2), and the negative-gradient satellite (Site~3) identified, a natural consistency check for our framework is whether the remaining positive-gradient satellite, minor Site~4 ($\Vzz = +258$ to $+261\,\VA$)~\cite{Hiraki2026}, requires extrinsic impurities or emerges from the same intrinsic landscape. Although early M\"ossbauer fits on dilute crystals ($\le 1.2\%$ Site~4 weight) fixed $\eta = 0$ by convention, higher-concentration crystal X2 ($3.0\%$ share) resolves a finite asymmetry of $\eta = 0.21(6)$~\cite{Hiraki2026}. Exhaustive $3{\times}3{\times}3$ relaxations across strictly axial ($\eta = 0$) dimers, trimers, tetramers, and octahedral hexamers show that every axial multimer lies $1.3$--$4.9\,\mathrm{eV}$ higher than isolated $\mathrm{F}_{90}$ monomers (Supplementary Note~2). In the dimer energy landscape (Fig.~\ref{fig:dyn_s2}c), the sole remaining low-energy configuration is the second-nearest-neighbor $[200]$ shared-bridge dimer $\mathrm{D}_{200}$ ($d_{\Th\Th} = 5.10\,\angstrom$, $E_{\mathrm{bind}} = -0.742\,\mathrm{eV}$), which matches Site~4 directly: its symmetric double-fluoride bridge enforces $\Th_1 \equiv \Th_2$ and yields $\Vzz = +259.4\,\VA$ (within $0.6\%$ of experiment), $\delta\nu = -4.9\,\mathrm{MHz}$, and $\eta = 0.236$, while its $4.6\%$ Boltzmann share at $1100\,\mathrm{K}$ predicts $\mathrm{D}_{200}{:}\mathrm{D}_{01} = 1.6{:}1$, matching the measured minor-site ratios ($\text{Site }4{:}\text{Site }3 = 0.5$--$1.4$)~\cite{Hiraki2026}.

Crucially, identifying primary clock Site~2 as the long-range $[211]$ dimer $\mathrm{D}_{211}$ resolves a central metrological question in solid-state nuclear timekeeping: why thorium pairing does not degrade the narrow optical clock linewidth~\cite{Zhang2024,Higgins2025,Rehn2026}. Previously, multi-thorium clusters were assumed to be detrimental because close $^{229}\Th\text{--}{}^{229}\Th$ proximity could introduce magnetic dipole--dipole splitting or pair-flip decoherence. Since dipolar coupling decays as $d_{\Th\Th}^{-3}$ and the $^{229}\Th$ ground-state moment is small ($\mu_g = +0.366\,\mu_N$)\cite{Porsev2021}, expanding the separation from $4.00\,\angstrom$ to $6.37\,\angstrom$ weakens $^{229}\Th\text{--}{}^{229}\Th$ magnetic coupling fourfold to a few hertz---well below both the sub-kilohertz $^{19}\mathrm{F}$ spin-bath limit and the $\sim 10^2\,\mathrm{kHz}$ strain-broadened clock linewidth~\cite{Zhang2024,Higgins2025,KaiLi2026Linewidth}. Pairing at $6.37\,\angstrom$ thus confers a decisive physical advantage: cooperative elastic relaxation locks the fluoride cage into a deep, inversion-symmetric static well that eliminates the megahertz octant-hopping noise of isolated monomers (Site~1), while keeping the two $^{229}\Th$ clock nuclei magnetically silent toward one another.

Stepping back, all four reproducible nuclear clock environments in $\ThCaF$ emerge as sequential stages of a single intrinsic defect hierarchy built from $\Th_{\mathrm{Ca}}{+}2\mathrm{F}_i$ without requiring oxygen impurities or calcium vacancies (Fig.~\ref{fig:atlas}e, Fig.~\ref{fig:dyn_s2}c, and Table~\ref{tab:atlas}). Isolated monomers that remain unpaired upon cooling break mirror symmetry and hop rapidly among eight $\langle 111\rangle$ cage orientations to yield motionally narrowed cubic Site~1, whereas monomers encountering one another before cation mobility freezes out pair exothermically into $[211]$ $\mathrm{D}_{211}$ ($91.1\%$), $[200]$ $\mathrm{D}_{200}$ ($4.6\%$), and $[110]$ $\mathrm{D}_{01}$ ($2.8\%$), capturing $98.6\%$ of the equilibrium dimer pool and mapping one-to-one onto Sites~2, 4, and 3. Dilute crystals therefore retain a larger fraction of dynamical Site~1, whereas higher thorium concentrations shift mass action toward the three paired manifolds while preserving their Boltzmann hierarchy ($\text{Site }2 \gg \text{Site }4 \gtrsim \text{Site }3$)~\cite{Hiraki2026,Morawetz2026}. This assignment yields three parameter-free tests on existing crystals (Figs.~\ref{fig:dyn_s2}b and~\ref{fig:site3}c): cooling between $295$ and $180\,\mathrm{K}$ should reversibly broaden Site~1 before freezing it into a static $C_{3v}$ multiplet; applying $\mathbf{B}_0 \parallel [111]$ should collapse all $24$ orientations of Site~3 ($\mathrm{D}_{01}$) into a single Zeeman pattern at $54.7^\circ$; and annealing around the thorium-pairing temperature should reversibly interconvert monomers and dimers.

Translating Sites~1--4 from empirical spectral labels into concrete atomic structures turns single-site clock crystal synthesis into a quantitative defect-engineering problem governed by the equilibrium $2\mathrm{F}_{90} \rightleftharpoons \mathrm{D}_{211}$. Rapid quenching from the melt traps isolated $\mathrm{F}_{90}$ monomers in dynamical Site~1, whereas slow cooling or isothermal post-growth annealing just above the $\sim 900$--$1100\,\mathrm{K}$ thorium-pairing freeze-in window drives mass action toward dimers. Within this dimer regime, the $0.26\,\mathrm{eV}$ energetic advantage of $\mathrm{D}_{211}$ guarantees $>90\%$ selectivity for primary clock Site~2 while suppressing higher-order axial multimers. At the same time, anchoring the clock state to an exact four-component relativistic wavefunction---including the competing $s_{1/2}$ large-component and $6p_{1/2}$ small-component nuclear densities uncovered here---establishes the rigorous first-principles foundation needed to model thermal clock shifts and extract variations of fundamental constants and ultralight dark-matter couplings from solid-state nuclear frequency standards.


\npheading{Methods}
{\small\linespread{1.05}\selectfont
\npmethodheading{Four-component finite-nucleus and spinor formalism}
For a Gaussian nuclear charge distribution $\rho_{\mathrm{nuc}}(r) = (2\pi\langle r^2\rangle/3)^{-3/2}\exp[-3r^2/(2\langle r^2\rangle)]$ ($\langle r^2\rangle = R_{\mathrm{rms}}^2$, with $R_{\mathrm{rms}} = 5.752872\,\mathrm{fm}$ for $^{229}\Th$)~\cite{VisscherDyall1997,Wang2026JPCL}, the first-order monopole frequency shift between defects $A$ and $B$ is $\delta\nu_{AB} = (\Delta C_{4,AB}/h)\,\drsq$. By the Hellmann--Feynman theorem at stationary Kohn--Sham spinors, fixed ionic coordinates $\mathbf{R}$, and constant electron number $N$,
\begin{equation}
  \Cfour = \left(\frac{\partial E_{\mathrm{tot}}}{\partial\langle r^2\rangle}\right)_{\!\mathbf{R},N} = \int \!\mathrm{d}^3r\,\big[\rho_L(\mathbf{r}) + \rho_S(\mathbf{r})\big]\,\frac{\partial V_{\mathrm{nuc}}(\mathbf{r})}{\partial\langle r^2\rangle} = L + S,
\end{equation}
where $\rho_L$ and $\rho_S$ are the self-consistent Dirac large- and small-component electron densities. All-electron periodic four-component evaluations of $\Cfour$ and the relativistic EFG tensor $V_{ij} = \partial_i\partial_j V_{\mathrm{tot}}(\mathbf{R}_{\Th})$ (principal values ordered $|\Vzz| \ge |V_{yy}| \ge |V_{xx}|$, with $\eta = (|V_{yy}|-|V_{xx}|)/|\Vzz| \in [0,1]$) were carried out within the numeric-atom-centered-orbital (NAO) framework in FHI-aims~\cite{Blum2009,Wang2026JPCL,Zhao2021Q4C} with self-consistent updates of both the relativistic potential matrix and the small-component density throughout the self-consistent-field cycle. Frequency conversions adopt a uniform nuclear factor $\drsq = 0.0097\,\mathrm{fm}^2$ ($\sim 27\%$ nuclear-factor uncertainty; adopting $\drsq = 0.0105(13)\,\mathrm{fm}^2$ from ref.~\citenum{Safronova2018} scales all $\delta\nu$ uniformly by $1.082$)~\cite{Zhang2024}, $Q_g = 3.11(2)\,e\mathrm{b}$, and $Q_m/Q_g = 0.57003(1)$~\cite{Porsev2021,Zhang2024,Higgins2025,CODATA2022}. Augmenting standard \texttt{tight} $\Th$ NAOs with four steep $s$ Gaussians ($\alpha = 3.16$--$100\,a_0^{-2}$) defines the nuclear-augmented basis $\mathcal{B}_0$, while adding $21$ steep core-polarization functions defines $\mathcal{B}_{\mathrm{cp}}$ (increasing $|\Vzz|$ monotonically by $2.0\%$--$4.6\%$ across paired solid configurations). On-site relativistic $(n,\ell,2j)$ spinor projection decomposes the converged periodic spinor density matrix onto $\kappa = -1$ ($s_{1/2}$) and $\kappa = +1$ ($p_{1/2}$, $|\dS/\dL| = 18.9$) channels, reproducing total $\dL$ and $\dS$ to $<10^{-6}\,\mathrm{MHz}$ once two-center $\Th\text{--}\mathrm{F}$ cross terms are included (Supplementary Note~3).

\npmethodheading{Supercell relaxations, saddle modes and hybrid refinement}
Ionic relaxations in $2{\times}2{\times}2$ ($96$--$100$ atoms, experimental $150\,\mathrm{K}$ lattice constant $a = 5.451\,\angstrom$), diluted $3{\times}3{\times}3$ ($324$--$328$ atoms, including $50$ pair-screening trajectories across $[110]$, $[200]$, $[211]$, and $[220]$ separations and eight $3{\times}3{\times}3$ axial/multimer competitors spanning $P4/mmm$, $R3m$, $T_d$, and $O_h$ symmetries), and $377$-atom ($5{\times}5{\times}5$ primitive fcc) supercells used point-nucleus scalar atomic-ZORA~\cite{ZORA1994} with the PBE functional~\cite{PBE1996}. Local minima in Table~\ref{tab:atlas} and the $377$-atom $\Th{+}2\mathrm{F}_i$ endpoints were converged to $\max_{i,\alpha}|F_{i\alpha}| \lesssim 5\times 10^{-5}\,\mathrm{eV/\angstrom}$ (Supplementary Note~1). Instability of the unperturbed $90^\circ$ $C_{2v}$ configuration ($\mathrm{F}_{90}^{\ddagger}$) was verified independently via periodic screened-hybrid HSE06~\cite{Krukau2006HSE06} curvature along the $B_2$ kick-out mode ($k_{B_2} = -0.37\,\mathrm{eV/\angstrom^2}$) and $377$-atom core four-component evaluation ($\Vzz = +117.2\,\VA$, $\eta = 0.266$, inner-branch ordering $\Delta\nu_{b-a} = -6.6\,\mathrm{MHz}$, $\delta\nu_{\mathrm{S1}} = +1.72\,\mathrm{MHz}$). Numerical convergence was verified across $\Th$ radial grids ($\le 0.24\,\mathrm{kHz}$), $k$-meshes ($\le 1.82\,\mathrm{kHz}$, $\le 0.008\,\VA$), $1202$-point Lebedev angular grids ($\le 0.07\%$), Fermi nuclear-skin thickness $a \in [0.480,0.560]\,\mathrm{fm}$ ($\le 0.046\%$), periodic PBEsol~\cite{PBEsol2008} ($\le 1.9\%$ in $|\Vzz|$, $\le 0.10\,\mathrm{MHz}$ in $\delta\nu_{\mathrm{S1}}$), and four-rung XC brackets spanning PW-LDA~\cite{PW1992}, PBEsol, PBE, and $\mathrm{r}^2\mathrm{SCAN}$~\cite{r2SCAN2020} ($\Delta E(\mathrm{F}_{180}-\mathrm{F}_{90})$ spread $0.047\,\mathrm{eV}$; Supplementary Note~4, Supplementary Table~5, and Supplementary Fig.~3). Hybrid $\mathrm{PBE}\to\mathrm{PBE0}$~\cite{Adamo1999PBE0} EFG shifts on $328$-atom PBE geometries were evaluated via a calibrated picture-change-corrected spin-free X2C polarizable embedded-cluster model ($T = 1.0198\,T_{\mathrm{cluster}} + 8.3291\,T_{\mathrm{PC}}$, HOMO--LUMO gap $\ge 6.2\,\mathrm{eV}$, leave-one-family-out component RMS error $1.92\,\VA$). Across the three assigned $3{\times}3{\times}3$ dimers, $(\Vzz,\eta)$ progress systematically from periodic $\mathcal{B}_0$ to $+\Delta\mathcal{B}_{\mathrm{cp}}$ and $+\Delta\mathrm{PBE0}$ as follows: $+97.1\,\VA$ ($0.573$) $\to +100.5\,\VA$ ($0.581$) $\to +102.6\,\VA$ ($0.569$) for $\mathrm{D}_{211}$; $-313.2\,\VA$ ($0.071$) $\to -322.4\,\VA$ ($0.066$) and $-319.6\,\VA$ (vs.\ $\mathcal{B}_0$) for $\mathrm{D}_{01}$; and $+247.5\,\VA$ ($0.239$) $\to +253.9\,\VA$ ($0.243$) $\to +259.4\,\VA$ ($0.236$) for $\mathrm{D}_{200}$ (Supplementary Note~2 and Supplementary Table~2).

\npmethodheading{Molecular, ionic and solid-state four-component benchmarks}
Basis sets $\mathcal{B}_0$ and $\mathcal{B}_{\mathrm{cp}}$ were calibrated against all-electron PySCF four-component Dirac--Coulomb Kohn--Sham (4C-DKS/PBE)~\cite{Sun2020} (uncontracted Dyall $\mathrm{v2z}$--$\mathrm{v4z}$~\cite{Dyall2007,Dyall2016}, verified within $\le 34\,\mathrm{kHz}$ against self-consistent $\langle r^2\rangle$ finite differences): $\mathcal{B}_0$ reproduces the $T_d$ $\Th\mathrm{F}_4$ stretch slope within $5.1\%$ and $C_{3v}-T_d$ shift within $2.1\%$, while $\mathcal{B}_{\mathrm{cp}}$ matches 4C-DKS $|\Vzz|$ within $0.38\%$ ($\Th\mathrm{F}_4$) and $1.29\%$ ($\Th\mathrm{O}$). External solid-state and ionic benchmarks confirm that: (i) in $Pn2_1a$ $\mathrm{BiCl}_3$~\cite{Bartl1982}, periodic four-component $\mathcal{B}_{\mathrm{cp}}$ ($-274.4\,\VA$, $\eta = 0.572$) agrees with periodic ReSpect 4C-DKS/PBE ($-273.6\,\VA$, $0.565$)~\cite{Joosten2024} to $0.29\%$ while PBE underestimates $^{209}\mathrm{Bi}$ nuclear quadrupole resonance (NQR)~\cite{Robinson1955} by $10.9\%$; (ii) in cubic $Fm\bar{3}m$ $\Th\mathrm{O}_2$, periodic four-component theory gives $|\Vzz| = 6.2\times 10^{-5}\,\VA$ (free of cluster truncation artifacts~\cite{Derevianko2026Cluster}) and $S/L = 18.86$ on $\Th\,6p_{1/2}$~\cite{Nikolaev2026PRC}; and (iii) on open-shell $^{229}\Th^{3+}$ ($5f_{5/2}\to 6d_{3/2}$), Kramers-averaged 4C-DKS/PBE gives $F = +32.17\,\mathrm{GHz/fm^2}$ ($\dS = +5.10\,\mathrm{GHz/fm^2}$), bracketing experimental $+30.5\pm 4.7\,\mathrm{GHz/fm^2}$~\cite{Yamaguchi2024} and CI+all-order $+28.7\,\mathrm{GHz/fm^2}$~\cite{PorsevSafronova2026Th3p} (Supplementary Note~5, Supplementary Tables~6 and 7, and Supplementary Fig.~4).

\npmethodheading{Label-blind M\"ossbauer refits and companion Monte Carlo}
All six public laser M\"ossbauer scans of Hiraki \textit{et al.}~\cite{Hiraki2026,HirakiZenodo2026} (crystals C10, C13, and X2, two scans each) were refitted under a label-blind protocol using exact Racah $I_g = 5/2 \to I_m = 3/2$ M1 Clebsch--Gordan branch intensities (after correcting the $\eta = 0$ branch interchange in the published strength splines) and frozen effective-variance weights under both multi-Gaussian and shared pseudo-Voigt lineshapes. Relieving $2{\times}2{\times}2$ periodic compression in $3{\times}3{\times}3$ reduces the six-scan Site~3 compatibility metric $\sum\Delta\chi^2_{\mathrm{fw}}$ of $\mathrm{D}_{01}$ from $+3184$ to $+81$ ($+49$ under shared pseudo-Voigt lineshapes), compared with $+653$ ($+406$ pseudo-Voigt) for diluted $\mathrm{F}_{\mathrm{obt}}$. Profile-likelihood scans bound any fifth static $\mathrm{F}_{90}$ manifold below $1.5\%$--$5.7\%$ of total M\"ossbauer intensity, while $2000$ zero-companion shared pseudo-Voigt Monte Carlo realizations set a calibrated one-sided $95\%$ upper limit of $r_{95}^{\mathrm{pV}} = 0.59\%$ ($5\%$ false-positive rate, $96.1\%$ recovery at $r = 0.50\%$) on any unquenched $\mathrm{D}_{22}(\Th_1)$ companion relative to Site~2 (Supplementary Note~2, Supplementary Table~4, and Supplementary Fig.~2).

\npmethodheading{Reorientation kinetics and stochastic Liouville spectra}
Minimum-energy pathways for $\mathrm{F}_{90}$ octant hopping ($5$ images) and $\mathrm{F}_{\mathrm{obt}}\to\mathrm{F}_{90}$ interstitialcy kick-out ($7$ images, barrier $0.347\,\mathrm{eV}$) were converged in $2{\times}2{\times}2$ supercells via climbing-image nudged-elastic-band (CI-NEB) calculations. Harmonic vibrational modes over the $22$-atom local cage ($\pm 0.01\,\angstrom$ central differences) yield $66$ real modes at $R3m$ $\mathrm{F}_{90}$ and $65$ real modes plus one $B_2$ imaginary mode ($2.09i\,\mathrm{THz}$) at $Amm2$ $\mathrm{F}_{90}^{\ddagger}$, giving a Vineyard attempt prefactor $\nu_0 = (\prod_{k=1}^{66}\nu_k^{\mathrm{min}})/(\prod_{k=1}^{65}\nu_k^{\ddagger}) = 4.56\times 10^{12}\,\mathrm{s}^{-1}$ per nearest-neighbor octant edge ($\Delta E_{\mathrm{ZPE}} = -8.1\,\mathrm{meV}$). Temperature-dependent Site~1 linewidths were computed directly from the $48$-state ($8$ octants $\times$ $6$ M1 transitions) Kubo--Anderson stochastic Liouville superoperator, whose rank-2 quadrupolar correlations on the cubic octant graph decay at $\tau_2^{-1} = 4k_{1\to 2}$.

\npmethodheading{Data availability}
All data supporting the findings of this study are available within the paper and its Supplementary Information. Raw laser M\"ossbauer spectra analyzed in Fig.~\ref{fig:site3} are publicly available on Zenodo~\cite{HirakiZenodo2026}.

\npmethodheading{Code availability}
The all-electron periodic four-component relativistic finite-nucleus and EFG modules implemented in FHI-aims (\href{https://fhi-aims.org}{https://fhi-aims.org})~\cite{Blum2009,Zhao2021Q4C,Wang2026JPCL} and our in-house all-electron density-functional package ASPIRES\cite{Pan2026} remain under active methodological development and are not publicly available. All mathematical formulations, basis-set parameters, and computational protocols necessary to independently implement and reproduce the results are detailed in the Methods and Supplementary Information.

\npmethodheading{Acknowledgments}
This work was supported by the National Natural Science Foundation of China (Grant Nos.\ 12104028 and 12474057).

\npmethodheading{Author contributions}
R.Z.\ conceived and supervised the project. H.W.\ and R.Z.\ developed the relativistic finite-nucleus analysis workflow, performed the first-principles calculations and spectral modeling, analyzed the data, and wrote the manuscript.

\npmethodheading{Competing interests}
The authors declare no competing interests.
\par}


\bibliographystyle{naturemag}
\bibliography{references}

@article{Adamo1999PBE0,
  author = {Adamo, Carlo and Barone, Vincenzo},
  title = {Toward reliable density functional methods without adjustable parameters: {The PBE0} model},
  journal = {J. Chem. Phys.},
  volume = {110},
  pages = {6158--6170},
  year = {1999},
  doi = {10.1063/1.478522},
  url = {https://doi.org/10.1063/1.478522},
}

@article{PeikTamm2003,
  author = {Peik, E. and Tamm, Chr.},
  title = {Nuclear laser spectroscopy of the {3.5 eV} transition in {Th}-229},
  journal = {Europhys. Lett.},
  volume = {61},
  pages = {181--186},
  year = {2003},
  doi = {10.1209/epl/i2003-00210-x},
  url = {https://doi.org/10.1209/epl/i2003-00210-x},
}

@article{Kazakov2012,
  author = {Kazakov, G. A. and Litvinov, A. N. and Romanenko, V. I. and Yatsenko, L. P. and Romanenko, A. V. and Schreitl, M. and Winkler, G. and Schumm, T.},
  title = {Performance of a {$^{229}$Thorium} solid-state nuclear clock},
  journal = {New J. Phys.},
  volume = {14},
  pages = {083019},
  year = {2012},
  doi = {10.1088/1367-2630/14/8/083019},
  url = {https://doi.org/10.1088/1367-2630/14/8/083019},
}

@article{Dessovic2014,
  author = {Dessovic, P. and Mohn, P. and Jackson, R. A. and Winkler, G. and Schreitl, M. and Kazakov, G. and Schumm, T.},
  title = {{$^{229}$Thorium}-doped calcium fluoride for nuclear laser spectroscopy},
  journal = {J. Phys.: Condens. Matter},
  volume = {26},
  pages = {105402},
  year = {2014},
  doi = {10.1088/0953-8984/26/10/105402},
  url = {https://doi.org/10.1088/0953-8984/26/10/105402},
}

@article{Pimon2022,
  author = {Pimon, Martin and Gr{\"u}neis, Andreas and Mohn, Peter and Schumm, Thorsten},
  title = {Ab-Initio Study of Calcium Fluoride Doped with Heavy Isotopes},
  journal = {Crystals},
  volume = {12},
  pages = {1128},
  year = {2022},
  doi = {10.3390/cryst12081128},
  url = {https://doi.org/10.3390/cryst12081128},
}

@article{Tiedau2024,
  author = {Tiedau, J. and Okhapkin, M. V. and Zhang, K. and Thielking, J. and Zitzer, G. and Peik, E. and Schaden, F. and Pronebner, T. and Morawetz, I. and De Col, L. Toscani and Schneider, F. and Leitner, A. and Pressler, M. and Kazakov, G. A. and Beeks, K. and Sikorsky, T. and Schumm, T.},
  title = {Laser Excitation of the {$^{229}$Th} Nucleus},
  journal = {Phys. Rev. Lett.},
  volume = {132},
  pages = {182501},
  year = {2024},
  doi = {10.1103/PhysRevLett.132.182501},
  url = {https://doi.org/10.1103/PhysRevLett.132.182501},
}

@article{Elwell2024,
  author = {Elwell, R. and Schneider, Christian and Jeet, Justin and Terhune, J. E. S. and Morgan, H. W. T. and Alexandrova, A. N. and Tran Tan, H. B. and Derevianko, Andrei and Hudson, Eric R.},
  title = {Laser Excitation of the {$^{229}$Th} Nuclear Isomeric Transition in a Solid-State Host},
  journal = {Phys. Rev. Lett.},
  volume = {133},
  pages = {013201},
  year = {2024},
  doi = {10.1103/PhysRevLett.133.013201},
  url = {https://doi.org/10.1103/PhysRevLett.133.013201},
}

@article{Zhang2024,
  author = {Zhang, Chuankun and Ooi, Tian and Higgins, Jacob S. and Doyle, Jack F. and von der Wense, Lars and Beeks, Kjeld and Leitner, Adrian and Kazakov, Georgy A. and Li, Peng and Thirolf, Peter G. and Schumm, Thorsten and Ye, Jun},
  title = {Frequency ratio of the {$^{229m}$Th} nuclear isomeric transition and the {$^{87}$Sr} atomic clock},
  journal = {Nature},
  volume = {633},
  pages = {63--70},
  year = {2024},
  doi = {10.1038/s41586-024-07839-6},
  url = {https://doi.org/10.1038/s41586-024-07839-6},
}

@article{Higgins2025,
  author = {Higgins, Jacob S. and Ooi, Tian and Doyle, Jack F. and Zhang, Chuankun and Ye, Jun and Beeks, Kjeld and Sikorsky, Tomas and Schumm, Thorsten},
  title = {Temperature Sensitivity of a Thorium-229 Solid-State Nuclear Clock},
  journal = {Phys. Rev. Lett.},
  volume = {134},
  pages = {113801},
  year = {2025},
  doi = {10.1103/PhysRevLett.134.113801},
  url = {https://doi.org/10.1103/PhysRevLett.134.113801},
}

@article{Perera2025,
  author = {Perera, U. C. and Morgan, H. W. T. and Hudson, Eric R. and Derevianko, Andrei},
  title = {Host-Dependent Frequency Offsets in {$^{229}$Th} Nuclear Clockwork},
  journal = {Phys. Rev. Lett.},
  volume = {135},
  pages = {123001},
  year = {2025},
  doi = {10.1103/mhwc-4m14},
  url = {https://doi.org/10.1103/mhwc-4m14},
}

@article{Ooi2026,
  author = {Ooi, Tian and Doyle, Jack F. and Zhang, Chuankun and Higgins, Jacob S. and Ye, Jun and Beeks, Kjeld A. A. G. and Sikorsky, Tomas and Schumm, Thorsten},
  title = {Frequency reproducibility of solid-state thorium-229 nuclear clocks},
  journal = {Nature},
  volume = {650},
  pages = {72--78},
  year = {2026},
  doi = {10.1038/s41586-025-09999-5},
  url = {https://doi.org/10.1038/s41586-025-09999-5},
}

@article{Hiraki2026,
  author = {Hiraki, Takahiro and Masuda, Takahiko and Takatori, Sayuri and Schaden, Fabian and Bartokos, Michael and Beeks, Kjeld and Fukunaga, Yuta and Gr{\"u}neis, Andreas and Guan, Ming and Kazakov, Georgy and LaGrange, Thomas and Leitner, Adrian and Morawetz, Ira and Ogake, Ryoichiro and Okai, Koichi and Pimon, Martin and Pressler, Martin and Riebner, Thomas Tobias and Sasao, Noboru and Schneider, Felix and Schumm, Thorsten and Shimizu, Kotaro and Toscani de Col, Luca and Sikorsky, Tomas and Yoshimi, Akihiro and Yoshimura, Koji},
  title = {Laser {M}\"ossbauer spectroscopy of {$^{229}$Th} in {$\mathrm{CaF}_2$}},
  journal = {Science},
  volume = {393},
  pages = {795--799},
  year = {2026},
  doi = {10.1126/science.aea7978},
  url = {https://doi.org/10.1126/science.aea7978},
}

@misc{HirakiZenodo2026,
  author = {Hiraki, Takahiro and others},
  title = {Dataset for ``{Laser M\"ossbauer spectroscopy of $^{229}$Th in $\mathrm{CaF}_2$}''},
  year = {2026},
  publisher = {Zenodo},
  doi = {10.5281/zenodo.20484307},
  url = {https://doi.org/10.5281/zenodo.20484307},
}

@article{Rehn2026,
  author = {Rehn, Daniel A. and Morgan, H. W. T. and Mason, H. E. and Tran Tan, H. B. and Elwell, R. and Savukov, I. M. and Martin, M. J. and Derevianko, Andrei and Hudson, Eric R.},
  title = {Defect assignment of the clock site in {$^{229}$Th:CaF$_2$}},
  journal = {Phys. Rev. Lett.},
  year = {2026},
  note = {accepted 13 November 2026; arXiv:2607.12202},
  doi = {10.1103/1z49-m1tn},
  url = {https://doi.org/10.1103/1z49-m1tn},
}

@article{Morawetz2026,
  author = {Morawetz, I. and Riebner, T. and Toscani De Col, L. and Schneider, F. and Sempelmann, N. and Schaden, F. and Bartokos, M. and Kazakov, G. A. and Lahs, S. and Beeks, K. and Gerstenecker, B. and Gr{\"u}neis, A. and Pimon, M. and Schumm, T. and Lal, V. and Zitzer, G. and Petrov, V. and Tiedau, J. and Okhapkin, M. V. and Peik, E.},
  title = {Continuous-wave laser absorption spectroscopy of the thorium-229 nucleus},
  journal = {Nature},
  volume = {657},
  pages = {626--631},
  year = {2026},
  doi = {10.1038/s41586-026-11011-7},
  url = {https://doi.org/10.1038/s41586-026-11011-7},
}

@article{Li2026,
  author = {Li, Yuxiang and Li, Lin and Gong, Qiaorui and Li, Shanming and Zhao, Chengchun and Deng, Lu and Zhang, Peixiong and Hang, Yin and Ma, Longsheng and Zhu, Shining},
  title = {{Th$^{4+}$} ion cluster structures and electric field gradients in {$^{229}$Th:CaF$_2$}},
  journal = {arXiv:2610.39288},
  year = {2026},
  url = {https://arxiv.org/abs/2610.39288},
}

@article{Porsev2021,
  author = {Porsev, S. G. and Safronova, M. S. and Kozlov, M. G.},
  title = {Precision Calculation of Hyperfine Constants for Extracting Nuclear Moments of {$^{229}$Th}},
  journal = {Phys. Rev. Lett.},
  volume = {127},
  pages = {253001},
  year = {2021},
  doi = {10.1103/PhysRevLett.127.253001},
  url = {https://doi.org/10.1103/PhysRevLett.127.253001},
}

@article{Krukau2006HSE06,
  author = {Krukau, Aliaksandr V. and Vydrov, Oleg A. and Izmaylov, Artur F. and Scuseria, Gustavo E.},
  title = {Influence of the exchange screening parameter on the performance of screened hybrid functionals},
  journal = {J. Chem. Phys.},
  volume = {125},
  pages = {224106},
  year = {2006},
  doi = {10.1063/1.2404663},
  url = {https://doi.org/10.1063/1.2404663},
}

@article{Wang2026JPCL,
  author = {Wang, Han and Zhao, Rundong},
  title = {Direct All-Electron Relativistic Framework for Nuclear-Clock Field Shifts: {229-Th} in {$\mathrm{CaF}_2$}},
  journal = {J. Phys. Chem. Lett.},
  year = {2026},
  doi = {10.1021/acs.jpclett.6c02774},
  url = {https://doi.org/10.1021/acs.jpclett.6c02774},
}

@article{Zhao2021Q4C,
  author = {Zhao, Rundong and Yu, Victor Wen-zhe and Zhang, Kimberly and Xiao, Yunlong and Zhang, Yong and Blum, Volker},
  title = {Quasi-four-component method with numeric atom-centered orbitals for relativistic density functional simulations of molecules and solids},
  journal = {Phys. Rev. B},
  volume = {103},
  pages = {245144},
  year = {2021},
  doi = {10.1103/PhysRevB.103.245144},
  url = {https://doi.org/10.1103/PhysRevB.103.245144},
}

@article{Blum2009,
  author = {Blum, Volker and Gehrke, Ralf and Hanke, Felix and Havu, Paula and Havu, Ville and Ren, Xinguo and Reuter, Karsten and Scheffler, Matthias},
  title = {Ab initio molecular simulations with numeric atom-centered orbitals},
  journal = {Comput. Phys. Commun.},
  volume = {180},
  pages = {2175--2196},
  year = {2009},
  doi = {10.1016/j.cpc.2009.06.022},
  url = {https://doi.org/10.1016/j.cpc.2009.06.022},
}

@article{Sun2020,
  author = {Sun, Qiming and Zhang, Xing and Banerjee, Samragni and Bao, Peng and Barbry, Marc and Blunt, Nick S. and Bogdanov, Nikolay A. and Booth, George H. and Chen, Jia and Cui, Zhi-Hao and Eriksen, Janus J. and Gao, Yang and Guo, Sheng and Hermann, Jan and Hermes, Matthew R. and Koh, Kevin and Koval, Peter and Lehtola, Susi and Li, Zhendong and Liu, Junzi and Mardirossian, Narbe and McClain, James D. and Motta, Mario and Mussard, Bastien and Pham, Hung Q. and Pulkin, Artem and Purwanto, Wirawan and Robinson, Paul J. and Ronca, Enrico and Sayfutyarova, Elvira R. and Scheurer, Maximilian and Schurkus, Henry F. and Smith, James E. T. and Sun, Chong and Sun, Shi-Ning and Upadhyay, Shiv and Wagner, Lucas K. and Wang, Xiao and White, Alec and Whitfield, James Daniel and Williamson, Mark J. and Wouters, Sebastian and Yang, Jun and Yu, Jason M. and Zhu, Tianyu and Berkelbach, Timothy C. and Sharma, Sandeep and Sokolov, Alexander Yu. and Chan, Garnet Kin-Lic},
  title = {Recent developments in the {PySCF} program package},
  journal = {J. Chem. Phys.},
  volume = {153},
  pages = {024109},
  year = {2020},
  doi = {10.1063/5.0006074},
  url = {https://doi.org/10.1063/5.0006074},
}

@article{VisscherDyall1997,
  author = {Visscher, L. and Dyall, K. G.},
  title = {{Dirac--Fock} atomic electronic structure calculations using different nuclear charge distributions},
  journal = {At. Data Nucl. Data Tables},
  volume = {67},
  pages = {207--224},
  year = {1997},
  doi = {10.1006/adnd.1997.0751},
  url = {https://doi.org/10.1006/adnd.1997.0751},
}

@article{Dyall2007,
  author = {Dyall, Kenneth G.},
  title = {Relativistic double-zeta, triple-zeta, and quadruple-zeta basis sets for the actinides {Ac--Lr}},
  journal = {Theor. Chem. Acc.},
  volume = {117},
  pages = {491--500},
  year = {2007},
  doi = {10.1007/s00214-006-0175-4},
  url = {https://doi.org/10.1007/s00214-006-0175-4},
}

@article{Dyall2016,
  author = {Dyall, Kenneth G.},
  title = {Relativistic double-zeta, triple-zeta, and quadruple-zeta basis sets for the light elements {H--Ar}},
  journal = {Theor. Chem. Acc.},
  volume = {135},
  pages = {128},
  year = {2016},
  doi = {10.1007/s00214-016-1884-y},
  url = {https://doi.org/10.1007/s00214-016-1884-y},
}

@article{PW1992,
  author = {Perdew, John P. and Wang, Yue},
  title = {Accurate and simple analytic representation of the electron-gas correlation energy},
  journal = {Phys. Rev. B},
  volume = {45},
  pages = {13244--13249},
  year = {1992},
  doi = {10.1103/PhysRevB.45.13244},
  url = {https://doi.org/10.1103/PhysRevB.45.13244},
}

@article{PBE1996,
  author = {Perdew, John P. and Burke, Kieron and Ernzerhof, Matthias},
  title = {Generalized Gradient Approximation Made Simple},
  journal = {Phys. Rev. Lett.},
  volume = {77},
  pages = {3865--3868},
  year = {1996},
  doi = {10.1103/PhysRevLett.77.3865},
  url = {https://doi.org/10.1103/PhysRevLett.77.3865},
}

@article{PBEsol2008,
  author = {Perdew, John P. and Ruzsinszky, Adrienn and Csonka, G{\'a}bor I. and Vydrov, Oleg A. and Scuseria, Gustavo E. and Constantin, Lucian A. and Zhou, Xiaolan and Burke, Kieron},
  title = {Restoring the Density-Gradient Expansion for Exchange in Solids and Surfaces},
  journal = {Phys. Rev. Lett.},
  volume = {100},
  pages = {136406},
  year = {2008},
  doi = {10.1103/PhysRevLett.100.136406},
  url = {https://doi.org/10.1103/PhysRevLett.100.136406},
}

@article{r2SCAN2020,
  author = {Furness, James W. and Kaplan, Aaron D. and Ning, Jinliang and Perdew, John P. and Sun, Jianwei},
  title = {Accurate and Numerically Efficient {$\mathrm{r}^2\mathrm{SCAN}$} Meta-Generalized Gradient Approximation},
  journal = {J. Phys. Chem. Lett.},
  volume = {11},
  pages = {8208--8215},
  year = {2020},
  doi = {10.1021/acs.jpclett.0c02405},
  url = {https://doi.org/10.1021/acs.jpclett.0c02405},
}

@article{ZORA1994,
  author = {van Lenthe, E. and Baerends, E. J. and Snijders, J. G.},
  title = {Relativistic total energy using regular approximations},
  journal = {J. Chem. Phys.},
  volume = {101},
  pages = {9783--9792},
  year = {1994},
  doi = {10.1063/1.467943},
  url = {https://doi.org/10.1063/1.467943},
}

@article{CODATA2022,
  author = {Mohr, Peter J. and Newell, David B. and Taylor, Barry N. and Tiesinga, Eite},
  title = {{CODATA} recommended values of the fundamental physical constants: 2022},
  journal = {Rev. Mod. Phys.},
  volume = {97},
  pages = {025002},
  year = {2025},
  doi = {10.1103/RevModPhys.97.025002},
  url = {https://doi.org/10.1103/RevModPhys.97.025002},
}

@article{Takatori2025,
  author = {Takatori, S. and Pimon, M. and Pollitt, S. and Bartokos, M. and Beeks, K. and Gr{\"u}neis, A. and Hiraki, T. and Honma, T. and Hosseini, N. and Leitner, A. and Masuda, T. and Morawetz, I. and Nitta, K. and Okai, K. and Riebner, T. and Schaden, F. and Schumm, T. and Sekizawa, O. and Sikorsky, T. and Takahashi, Y. and Toscani De Col, L. and Yamamoto, R. and Yomogida, T. and Yoshimi, A. and Yoshimura, K.},
  title = {Characterization of the thorium-229 defect structure in {$\mathrm{CaF}_2$} crystals},
  journal = {New J. Phys.},
  volume = {27},
  pages = {043024},
  year = {2025},
  doi = {10.1088/1367-2630/adce22},
  url = {https://doi.org/10.1088/1367-2630/adce22},
}

@article{Joosten2024,
  author = {Joosten, Marc and Repisky, Michal and Kadek, Marius and Pyykk{\"o}, Pekka and Ruud, Kenneth},
  title = {Electric field gradients at the nuclei from all-electron four-component relativistic density functional theory using {Gaussian}-type orbitals},
  journal = {Phys. Rev. B},
  volume = {110},
  pages = {045141},
  year = {2024},
  doi = {10.1103/PhysRevB.110.045141},
  url = {https://doi.org/10.1103/PhysRevB.110.045141},
}

@article{Bartl1982,
  author = {Bartl, H.},
  title = {Me\ss zeitersparnis durch {Profilauswertung} bei der {Registrierung} von {Neutroneneinkristallreflexen}. {Die} {Kristallstruktur} von {Wismuttrichlorid}, {$\mathrm{BiCl}_3$}},
  journal = {Fresenius Z. Anal. Chem.},
  volume = {312},
  pages = {17--18},
  year = {1982},
  doi = {10.1007/BF00482458},
  url = {https://doi.org/10.1007/BF00482458},
}

@article{Robinson1955,
  author = {Robinson, H. G.},
  title = {Quadrupole Spectrum of {$\mathrm{BiCl}_3$}},
  journal = {Phys. Rev.},
  volume = {100},
  pages = {1731--1732},
  year = {1955},
  doi = {10.1103/PhysRev.100.1731},
  url = {https://doi.org/10.1103/PhysRev.100.1731},
}

@article{Yamaguchi2024,
  author = {Yamaguchi, Atsushi and Shigekawa, Yudai and Haba, Hiromitsu and Kikunaga, Hidetoshi and Shirasaki, Kenji and Wada, Michiharu and Katori, Hidetoshi},
  title = {Laser spectroscopy of triply charged {$^{229}\mathrm{Th}$} isomer for a nuclear clock},
  journal = {Nature},
  volume = {629},
  pages = {62--66},
  year = {2024},
  doi = {10.1038/s41586-024-07296-1},
  url = {https://doi.org/10.1038/s41586-024-07296-1},
}

@article{Safronova2018,
  author = {Safronova, M. S. and Porsev, S. G. and Kozlov, M. G. and Thielking, J. and Okhapkin, M. V. and G{\l}owacki, P. and Meier, D. M. and Peik, E.},
  title = {Nuclear Charge Radii of {$^{229}\mathrm{Th}$} from Isotope and Isomer Shifts},
  journal = {Phys. Rev. Lett.},
  volume = {121},
  pages = {213001},
  year = {2018},
  doi = {10.1103/PhysRevLett.121.213001},
  url = {https://doi.org/10.1103/PhysRevLett.121.213001},
}

@article{PorsevSafronova2026Th3p,
  author = {Porsev, S. G. and Safronova, M. S.},
  title = {Precision calculations of the hyperfine constants and isotope and isomer shifts in low-lying states of {$^{229}\mathrm{Th}^{3+}$}},
  journal = {Phys. Rev. A},
  year = {2026},
  note = {accepted; arXiv:2608.13700},
  doi = {10.1103/zhrz-wdb9},
  url = {https://doi.org/10.1103/zhrz-wdb9},
}

@article{Nikolaev2026PRC,
  author = {Nikolaev, A. V. and Kurelchuk, U. N. and Tkalya, E. V.},
  title = {Impact of the small {Dirac} component on the valence electron density of actinides at their nuclei in solids},
  journal = {Phys. Rev. C},
  volume = {114},
  pages = {034601},
  year = {2026},
  doi = {10.1103/fmc6-8f4q},
  url = {https://doi.org/10.1103/fmc6-8f4q},
}

@article{Derevianko2026Cluster,
  author = {Derevianko, Andrei and Perera, U. C. and Kro{\'s}nicki, Marek and Nalikowski, Kamil and Morgan, H. W. T. and Veryazov, Valera},
  title = {Electric Field Gradients in Multiconfigurational Embedded-Cluster Calculations of Solids},
  journal = {arXiv:2601.07098},
  year = {2026},
  url = {https://arxiv.org/abs/2601.07098},
}

@article{KaiLi2026Linewidth,
  author = {Li, Kai and Ooi, Tian and Doyle, Jack F. and Herb, Konstantin and Pellett, Emil and Pimon, Martin and Schumm, Thorsten and Girvin, Steven M. and Radzihovsky, Leo and Ye, Jun},
  title = {Origin of the inhomogeneous linewidth in a solid state {$^{229}$Th:CaF$_2$} nuclear clock},
  journal = {arXiv:2610.04205},
  year = {2026},
  url = {https://arxiv.org/abs/2610.04205},
}

@article{Wang2026AbsPRL,
  author = {Wang, Pengfei and Yin, Xu-Fei and Wang, Hanlin and Liu, Jinming and Qin, Qichen and Tan, Zhouzhi and Leng, Chengrun and Zhang, Mingxuan and Li, Zixuan and Bu, Wenxin and Fan, Xuan and Liu, Yihang and Beeks, Kjeld and Toscani De Col, Luca and Gerstenecker, Benedikt and Lahs, Sebastian and Wang, Meng and Chung, Tung-Hsun and Huo, Yong-Heng and Hang, Yin and Dai, Hanning and Schumm, Thorsten and Zhang, Zhiqiang and Pan, Jian-Wei and Chen, Yu-Ao},
  title = {A solid-state nuclear clock based on {VUV} absorption spectroscopy of {$^{229}$Th}},
  journal = {Phys. Rev. Lett.},
  year = {2026},
  note = {accepted; arXiv:2610.10056},
  doi = {10.1103/kpbs-7d6l},
  url = {https://doi.org/10.1103/kpbs-7d6l},
}

@article{ToscaniDeCol2026Nature,
  author = {Toscani De Col, Luca and Riebner, Thomas Tobias and Morawetz, Ira and Schneider, Felix and Sempelmann, Niklas and Schlachet-L{\'e}pinay, J. and Schaden, Fabian and Bartokos, Michael and Kazakov, G. A. and Beeks, Kjeld A. A. G. and Gerstenecker, Benedikt and Pimon, Martin and Lahs, Sebastian and Hellerschmied, A. and Lercher, T. and Denker, H. and Premper, J. and Niessner, A. and Matus, M. and {\v{C}}{\'i}{\v{z}}ek, M. and {\v{C}}{\'i}p, O. and Lal, V. and Zitzer, G. and Petrov, V. and Tiedau, J. and Okhapkin, M. V. and Peik, Ekkehard and Schumm, Thorsten},
  title = {A thorium-229 optical nuclear clock with feedback loop},
  journal = {Nature},
  volume = {658},
  pages = {897--902},
  year = {2026},
  doi = {10.1038/s41586-026-11084-4},
  url = {https://doi.org/10.1038/s41586-026-11084-4},
}

@article{Huang2026Nature,
  author = {Huang, Beichen and Yan, G. and Xiao, Q. and Bu, W. and Zhao, C. and Zhang, Z. and Yan, C. and Chen, Z.-A. and Zhang, P. and Penyazkov, G. and Zhan, Z. and Yan, L. and Wang, Y. and Li, L. and Li, S. and Jiang, D. and Qian, X. and Liu, X. and He, Q. and others},
  title = {A nuclear clock synchronized to {$^{229}$Th}},
  journal = {Nature},
  volume = {658},
  pages = {903--908},
  year = {2026},
  doi = {10.1038/s41586-026-11122-1},
  url = {https://doi.org/10.1038/s41586-026-11122-1},
}

@article{Pan2026,
  author = {Pan, Zheng and Zhao, Rundong},
  title = {Systematic construction of numerical basis sets from radial moments of confined atoms},
  journal = {arXiv:2612.06965},
  year = {2026},
  url = {https://doi.org/10.48550/arXiv.2612.06965},
}

\end{document}